\documentclass{tether}

\usepackage{url}            
\usepackage{amsfonts}       
\usepackage{nicefrac}       
\usepackage{microtype}      
\usepackage{makecell}

\newcommand{\model}{CACO}

\title{Gradient-Free Cross-Subject Generalization in Intracortical Motor Decoding}

\author[1]{Tommaso~Boccato}
\author[1]{Michał~Olak}
\author[1]{Margarida~Sousa}
\author[1]{Moein~Khajehnejad}
\author[1]{Forough~Habibollahi}
\author[1]{Francesco~Sheiban}
\author[1]{Matteo~Ferrante}

\affiliation[1]{Tether Evo}

\email{tommaso.boccato@tether.io}

\begin{document}

\begin{abstract}
Intracortical motor decoders translate neural activity recorded by implanted electrode arrays into intended movements, restoring control of cursors or prosthetic limbs to people with paralysis. Transferring such a decoder to a new subject (let alone to a new task) is especially hard: implants differ in channel count and location, so there is no correspondence between subjects' channels, and similar-looking activity can mean different things across subjects. Existing decoders therefore require gradient-based fine-tuning---and thus fresh calibration data and hardware accelerators---before they can run on a new subject. We introduce \textbf{\model{}} (\textbf{CA}libration-in-\textbf{CO}ntext), a cross-attention decoder that generalizes to new subjects, and even new tasks, \emph{gradient-free}, adapting from a handful of \textbf{labeled} calibration trials with no update to its parameters. Building on SPINT---whose \emph{neural-ID encoder produces} per-channel embeddings from calibration data rather than learning them per channel---\model{} redesigns that encoder to also condition on the calibration \emph{labels}, recovering each channel's functional contribution to behavior---the information a label-blind encoder cannot capture across subjects. Across five non-human-primate datasets, \model{} generalizes to unseen subjects where POYO and SPINT fail, and shows early signs of generalization to unseen tasks; and merely to reach its gradient-free accuracy, a fine-tuned baseline needs substantial gradient-based adaptation. \model{} thus points toward motor BCIs that work out of the box, with minimal calibration and on-device inference.
\end{abstract}

\maketitle

\section{Introduction}\label{sec:intro}

Brain--computer interfaces (BCIs) are steadily moving beyond the laboratory toward everyday assistive use \cite{card_long-term_2026,mccart2026fettuccine}. Cursor-control systems and speech neuroprostheses are striking examples, enabled by the growing availability of large neural datasets \cite{willett2023high,Card2024}, by rapid progress in deep learning and generative AI, and by the sustained effort of the scientists, engineers, clinicians, and participants working in the field. Yet several obstacles still stand between these demonstrations and the broad deployment that would let the technology improve many more lives.

\paragraph{Non-stationarity}

The first obstacle is the non-stationarity of neural signals: temporal drift gradually degrades the performance of the deployed decoder. Its causes are partly intrinsic to neural dynamics and partly specific to the recording modality (e.g., micro-movements of intracortical arrays). The community has made substantial progress here---session-specific \cite{willett2023high,Card2024,boccato2026brainwhisperer} and even session-informed \cite{le2025spint} front-ends feeding a shared decoder, architectures with aggressive normalization \cite{feghhi2025timemasked,zhang2026decoding}, an emphasis on representation learning \cite{feng2026do}, and, more recently, large-scale self-supervised pretraining \cite{zhang2026decoding,neuralink2026pretraining}. These advances have lowered the frequency of recalibration without eliminating the need for it.

\paragraph{Out-of-distribution generalization}

A harder problem is endowing decoders with strong generalization to out-of-distribution recordings: beyond new sessions (above), to \emph{new subjects} and even \emph{new tasks}. This matters because decoders used in practice are typically trained on many hours of data from a single task and the very subject on which they will be deployed. Requiring every new user to undergo an exhausting calibration campaign---long enough to train or fine-tune a model from their own data---is incompatible with wide adoption. Fine-tuning a large pretrained model is only a partial remedy: although it reduces the amount of calibration data, it retains the computational cost (memory, hardware accelerators) of gradient-based adaptation. Real deployments, however, often demand edge devices or on-device inference, for latency and for privacy---exactly the setting where those costs are prohibitive.

\paragraph{Why intracortical cross-subject transfer is especially hard}

Cross-subject generalization is particularly difficult for intracortical recordings, e.g., from Utah arrays---an invasive but uniquely promising modality for BCIs given its high spatial and temporal resolution and signal-to-noise ratio. Unlike scalp EEG, where electrodes follow standardized layouts that fix the channel count and preserve a degree of anatomical correspondence across subjects, intracortical implants share none of these regularities: subjects are implanted with a variable number of arrays, in variable cortical locations, with no correspondence between one subject's channels and another's. This absence of a common ``neural vocabulary'' across subjects is precisely what has prevented intracortical decoding from reproducing the recipe behind foundation models in speech (e.g., Whisper \cite{radford2022robustspeechrecognitionlargescale}, pretrained on $\sim$680k hours of audio) and language (large text corpora). Audio from different speakers reduces to spectral-feature sequences with patterns that are robust to inter-subject variability, and all text is built from a shared, finite symbol set; for intracortical signals it is not even clear how best to tokenize or embed the data \cite{d'agostino2026evaluating}, let alone whether a shared cross-subject vocabulary exists.

\paragraph{Related work}\label{sec:related-work}

NDT3 \cite{ye2025a} is an autoregressive foundation model that tackles these questions with a minimally opinionated tokenization (spatio-temporal patches over the raw signals), pretrained on $\sim$2k hours of recordings. It can generalize to new subjects, but only after being fine-tuned on data from those subjects. The process is not cheap given its 350M parameters, and beyond roughly 1.5 hours of calibration data it shows no advantage over a model trained from scratch. POYO \cite{azabou2023a} is a Perceiver-IO--based transformer \cite{jaegle2022perceiver} with a principled tokenization in which each recording channel's spikes are mapped to learnable, unit-specific embeddings that become the model's input; because those embeddings are tied to units seen in training, POYO too must be fine-tuned before it can operate on a new subject.

The approach closest to our goal is SPINT \cite{le2025spint}. SPINT is a simple cross-attention decoder that generalizes \textbf{without any gradient update} to new \emph{sessions} of the \emph{same} subject, from only a handful of calibration trials. Its central insight, which we also find compelling, is to stop learning per-channel embeddings from the training set and instead train end-to-end a \emph{neural-ID encoder} that \emph{produces} those embeddings from a set of calibration trials---generating, for each channel, a ``blueprint'' of the unit(s) it samples in its current spatio-temporal context. Because this blueprint is computed from data rather than memorized per channel, the decoder is naturally robust to the channel reordering and drift that occur across sessions of a single subject. A key limitation of SPINT, and the motivation for this work, is that \textbf{its neural-ID encoder is agnostic to the behavioral labels of the calibration trials}. Within a single subject, this omission is of limited consequence: the relationship between each channel's activity and behavior is largely preserved across sessions and can be absorbed into the decoder's weights during training. Across subjects, however, this assumption no longer holds. Two subjects' recordings can exhibit similar-looking activity that \emph{means} different things: analogous units may have opposite preferred movement directions, or the tuning may be arranged altogether differently across the array. A channel's activity is therefore ambiguous on its own---only by reading the calibration trials' \emph{behavioral labels} can a decoder discover, on a new subject, which movements a given channel actually predicts. An encoder blind to those labels cannot resolve this ambiguity, and SPINT does not generalize across subjects.

\paragraph{Contribution}

We introduce \textbf{\model{}} (\textbf{CA}libration-in-\textbf{CO}ntext), a motor decoder that aims to generalize to new subjects---and even new tasks---\emph{out of the box}, with no update to its parameters after deployment (gradient-free, no fine-tuning) and from an extremely small set of labeled calibration trials. These properties translate into minimal calibration effort for the user and the ability to run on edge devices. \model{} keeps SPINT's backbone but replaces the neural-ID encoder with a redesigned module that conditions on a set of \textbf{labeled} calibration trials to estimate the \emph{functional contribution} of each channel to the behavioral targets, and uses those relationships to inform prediction. In our experiments, \model{} generalizes with limited loss of accuracy to new subjects performing the same tasks as in training, and shows sparks of generalization even to new datasets with different subjects \emph{and} tasks; the baselines fail in all of these settings. Strikingly, even when the baselines are allowed to \emph{fine-tune} on the very same calibration trials that \model{} consumes gradient-free, they never match fine-tuned \model{}; and even just to reach \textbf{\model{}'s own gradient-free performance}---the accuracy \model{} attains on an unseen subject with \emph{no parameter update at all}---a fine-tuned baseline needs substantial gradient-based adaptation: POYO requires no fewer than \textbf{$\sim$87 steps} (more than 10k training windows), while the original SPINT reaches it in only \textbf{one of the four conditions} tested.

\section{Methods}\label{sec:methods}

\subsection{Notation}\label{sec:notation}

A decoding example is a window of binned spiking activity $X \in \mathbb{R}^{N \times W}$ and its associated behavioral target $Y = [\boldsymbol{v}_x, \boldsymbol{v}_y]^{\top} \in \mathbb{R}^{C \times W}$, where $N$ is the number of recording channels, $W$ the window length in time bins, and $C$ the number of behavioral covariates. In every task considered here $C = 2$: the two covariates are velocities along two orthogonal axes of a common reference frame, measured with different instruments across datasets (cursor vs.\ hand velocity) but always expressed in the same 2-D frame. Unlike the original SPINT, which predicts only the last time bin, \model{} predicts the target for \emph{every} bin of the window, for consistency with the POYO evaluation pipeline we adopt as our reference. Throughout, $N$ varies across subjects and even across sessions of the same subject (e.g., Perich, when spike sorting yields different unit counts); the architecture is built to be agnostic to $N$. We use $W = 50$ bins (20\,ms bins, i.e., a 1\,s window) for the decoding window, and $V = 150$ bins for the calibration windows.

\subsection{Datasets and Tasks}\label{sec:datasets}

We evaluate on five publicly available non-human-primate motor datasets that span distinct behaviors and recording conditions: \textbf{Perich} \cite{PERICH2018964} center-out (CO) and random-target (RT) reaches (planar manipulandum, cursor velocity; monkeys C/M/J and held-out subject T); \textbf{Churchland} \cite{churchland_neural_2012} maze (delayed reaches around virtual barriers, cursor velocity; Jenkins, Nitschke); \textbf{Flint} \cite{Flint_2012} center-out (hand velocity); \textbf{O'Doherty} \cite{Makin_2018} continuous random-target reaching (self-paced, fingertip velocity; indy/loco); and the \textbf{NLB Maze} \cite{pei2021neural} (the same maze paradigm and monkey as Churchland, but with hand velocity and a different processing pipeline). Although the labels ``CO'' and ``RT'' are reused across datasets, the underlying protocols differ (instructed-delay center-out vs.\ maze vs.\ continuous random target; cursor vs.\ hand velocity); the labels serve only as task identifiers and do not denote identical behaviors. The datasets are summarized in Table~\ref{tab:datasets}.

\begin{table}[h]
  \caption{Summary of the datasets used in this work. Channels is the number of recording channels per session---or of sorted units, for datasets processed with spike sorting---reported as a range when it varies across sessions. The total number of subjects counts unique individuals, as some subjects appear in more than one dataset.}
  \label{tab:datasets}
  \tablebox{%
    \begin{tabular*}{\linewidth}{@{\extracolsep{\fill}}lllrrrr@{}}
      \toprule
      Dataset & Regions & Tasks & Subjects & Sessions & Channels & \makecell[r]{Recording\\hours} \\
      \midrule
      Perich     & M1, PMd & CO, RT & 4 & 111 & 18--353 & 43.0 \\
      Churchland & M1      & Maze   & 2 & 9   & 191     & 18.7 \\
      Flint      & M1      & CO     & 1 & 5   & 189--196 & 0.89 \\
      O'Doherty  & M1, S1  & RT     & 2 & 47  & 81--191 & 13.7 \\
      NLB Maze   & M1      & Maze   & 1 & 1   & 142     & 0.08 \\
      \midrule
      Total      &         &        & 8 & 173 &         & 76.4 \\
      \bottomrule
    \end{tabular*}%
  }
\end{table}

\paragraph{Trials and scored segments}

We inherit POYO's trial definitions and evaluation segments verbatim, so that every model is trained and scored on exactly the same time intervals. For each task, only the task-relevant bins contribute to the metric (the reach period for center-out reaches, the random-target period for RT), while held and invalid bins are down-weighted or excluded (Section~\ref{sec:training}).

\paragraph{Splits}

Each session is divided into contiguous train/validation/test blocks with ratios $0.7 / 0.1 / 0.2$, cut at valid-trial boundaries. Contiguous (rather than random) splitting mirrors deployment, where the model is calibrated on earlier data and run on later data, and avoids temporal leakage between train and test. The first $10$ trials of each validation/test block are reserved as the \textbf{calibration pool} from which \model{} draws its labeled calibration trials; these trials are never scored. Cross-subject and cross-dataset generalization is evaluated by holding entire subjects/datasets out of training and scoring them with calibration-only (gradient-free) adaptation (Section~\ref{sec:setup}).

\subsection{Pre-processing}\label{sec:preprocessing}

Spike trains are binned into non-overlapping 20\,ms bins, yielding, per channel, a sequence of spike counts that we treat as a real-valued feature vector; a decoding example is the $N \times W$ matrix of such counts over a 1\,s window. No spike-sorting or channel-correspondence assumptions are made across subjects: $N$ is whatever the session provides, and channels are treated as an unordered set (Section~\ref{sec:architecture}). Behavioral targets are normalized by a fixed per-dataset constant, $Y \leftarrow Y / \sigma_{\mathrm{d}}$, following POYO ($\sigma_{\mathrm{d}} = 20, 800, 200, 0.4$ for Perich, Churchland, O'Doherty, and Flint respectively).

\paragraph{Windowing}

Training examples tile each session's eligible interval with non-overlapping $W$-bin windows (stride $=W$), every bin of which contributes to the training loss, weighted by its movement phase (Section~\ref{sec:training}; unlabeled bins are excluded)---POYO-style whole-window decoding. To decorrelate window boundaries across epochs, the entire per-session window grid is shifted by a random offset drawn in $[0, W)$ at the start of each epoch (per-epoch jitter), leaving the number of windows unchanged. Validation and test use $50\%$-overlap windows (stride $=W/2$), later stitched into trial-level predictions (Section~\ref{sec:training}).

\subsection{Architecture}\label{sec:architecture}

\begin{figure}[t]
    \centering
    \includegraphics[width=0.8\linewidth]{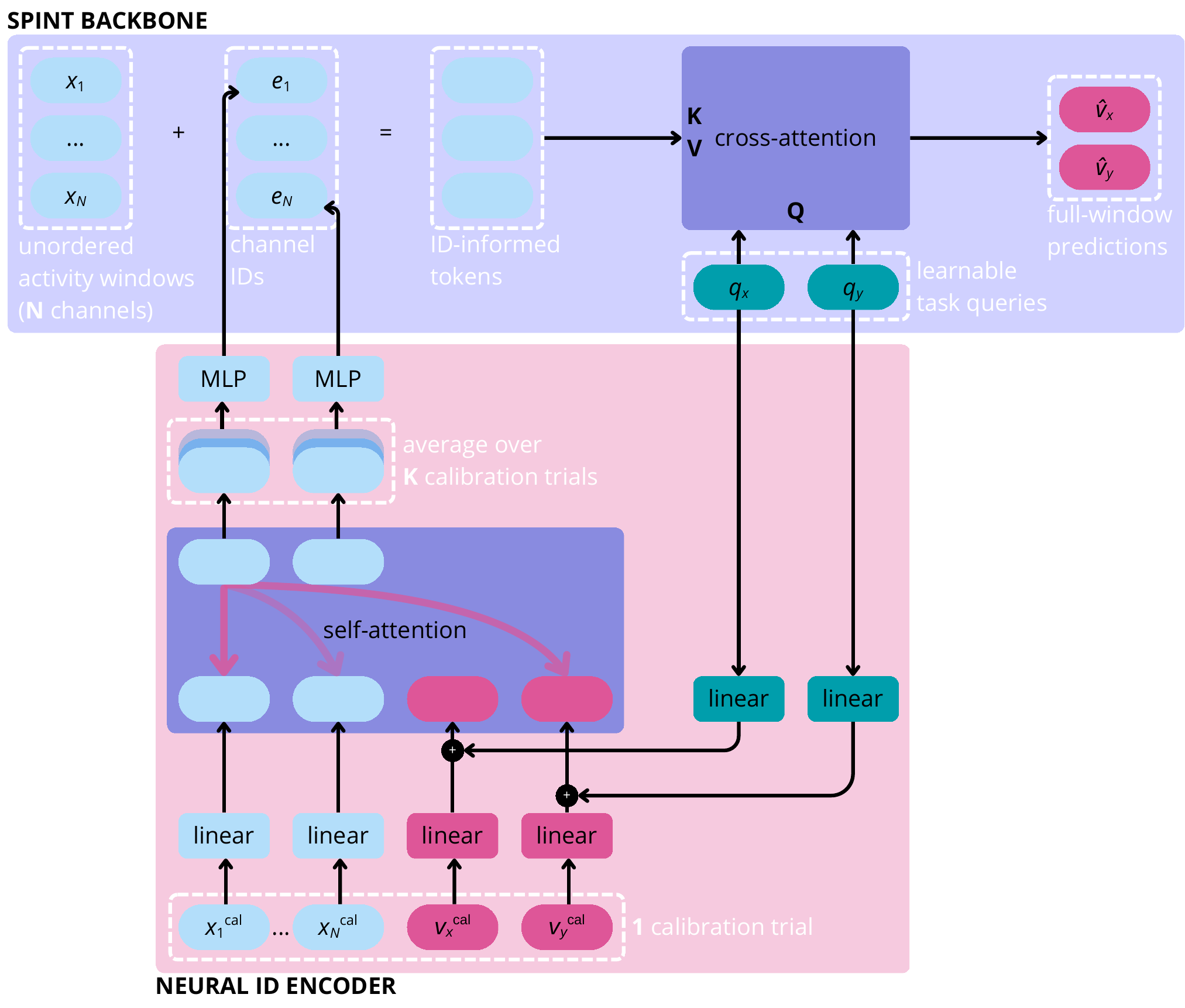}
    \caption{\textbf{\model{} architecture.} \model{} couples SPINT's cross-attention \textbf{backbone} (top) with a label-aware \textbf{neural-ID encoder} (bottom). \emph{Backbone:} the $N$ channels of a decoding window form the activity matrix $X\in\mathbb{R}^{N\times W}$ (each channel an unordered length-$W$ token); adding the per-channel embeddings $E$ from the encoder gives ID-informed tokens $X+E$, projected by the read-in $f_{\mathrm{in}}$ and used as keys/values of the cross-attention stack, whose two shared \textbf{learnable task queries} $Q=[\boldsymbol{q}_x,\boldsymbol{q}_y]^{\top}$ read out the full-window velocities $\hat{Y}=[\hat{\boldsymbol{v}}_x,\hat{\boldsymbol{v}}_y]^{\top}$. \emph{Neural-ID encoder:} from each calibration window $(X^{\mathrm{cal}}_i,Y^{\mathrm{cal}}_i)$ it forms channel tokens $\Phi_i=f_{X}(X^{\mathrm{cal}}_i)$ and behavioral tokens $\Psi_i=f_{Y}(Y^{\mathrm{cal}}_i)+R$ (role embedding $R=f_{Q}(Q)$); a \textbf{single self-attention block} lets each channel token attend to the other channels \emph{and} to the labeled behavior; the channel outputs are averaged over the $K$ calibration windows and passed through the MLP $g$ to give $E$. The original SPINT encoder is the special case that drops the behavioral tokens $\Psi_i$ and the self-attention (channels fingerprinted in isolation).}
    \label{fig:architecture}
\end{figure}

\model{} shares SPINT's backbone and differs only in the neural-ID encoder (Figure~\ref{fig:architecture}). We first describe the backbone, then the encoder---the core of our proposal.

\subsubsection{Backbone}

Given a decoding window $X \in \mathbb{R}^{N \times W}$ (each channel is a token carrying its length-$W$ activity) and per-channel embeddings $E \in \mathbb{R}^{N \times W}$ produced by the neural-ID encoder, the backbone adds the two and projects them to the backbone hidden dimension $H = 512$ through a shared read-in MLP $f_{\mathrm{in}}(\cdot)$ (a $\mathrm{Linear}(W\!\to\!H)$, ReLU, $\mathrm{Linear}(H\!\to\!H)$):
\begin{equation}
    Z \;=\; f_{\mathrm{in}}\!\big(X + E\big) \;\in\; \mathbb{R}^{N \times H}.
\end{equation}
Decoding is a stack of $L = 3$ pre-norm cross-attention layers (64 attention heads) in which the behavioral queries attend to the $N$ channel tokens:
\begin{equation}
    \tilde{Q} \;=\; f_{\mathrm{in}}(Q), \qquad
    O \;=\; \mathrm{CrossAttn}\big(\tilde{Q},\, Z,\, Z\big) \;\in\; \mathbb{R}^{C \times H}, \qquad
    \hat{Y} \;=\; f_{\mathrm{out}}(O) \;\in\; \mathbb{R}^{C \times W}.
\end{equation}
Here $Q = [\boldsymbol{q}_x, \boldsymbol{q}_y]^{\top} \in \mathbb{R}^{C \times W}$ are \textbf{learnable query vectors, one per covariate}, natively of length $W$ and projected to $\mathbb{R}^{H}$ by the \emph{same} read-in MLP $f_{\mathrm{in}}$ used for the channel tokens. The same two queries are used for \emph{every} task: because all tasks share the same two velocity covariates in a common reference frame, a single pair of queries suffices, and---crucially---this lets \model{} be applied to tasks unseen in training without initializing and learning new queries. A final linear read-out $f_{\mathrm{out}}(\cdot)$, a $\mathrm{Linear}(H\!\to\!W)$ shared across queries, maps each query's output back to the window, so $\hat{Y} \in \mathbb{R}^{C \times W}$ is a full per-bin, per-covariate velocity trajectory, one prediction per input bin. A per-channel dropout mask is applied to $X + E$ before read-in, and padded channels (from mixed-$N$ batches) are hidden from attention by a key-padding mask.

\subsubsection{Neural-ID Encoder (\model{})}

The encoder produces the channel embeddings $E$ from a set of $K$ \textbf{labeled} calibration examples---one $V$-bin window drawn from each of $K$ calibration trials---$\{(X^{\mathrm{cal}}_i, Y^{\mathrm{cal}}_i)\}_{i=1}^{K}$, with $X^{\mathrm{cal}}_i \in \mathbb{R}^{N \times V}$ and $Y^{\mathrm{cal}}_i \in \mathbb{R}^{C \times V}$. For each trial it builds a set of tokens by embedding the channel activity and the behavioral labels into $\mathbb{R}^{D}$ (the encoder token dimension $D = 128$, with 16 attention heads):
\begin{equation}
    \Phi_i \;=\; f_{X}\!\big(X^{\mathrm{cal}}_i\big) \;\in\; \mathbb{R}^{N \times D},
    \qquad
    \Psi_i \;=\; f_{Y}\!\big(Y^{\mathrm{cal}}_i\big) \;+\; R \;\in\; \mathbb{R}^{C \times D},
\end{equation}
where $\Phi_i$ are the $N$ channel tokens and $\Psi_i$ the $C$ behavioral tokens. The role embedding $R = f_{Q}(Q) \in \mathbb{R}^{C \times D}$ is a linear projection of the backbone's learnable queries $Q$; adding it to the behavioral tokens tells the encoder which covariate each label row belongs to, and ties the encoder's notion of ``behavior'' to the backbone's. A single self-attention block then lets each channel token attend to every other channel token \emph{and} to the labeled behavioral tokens---learning the functional relationship between each channel's activity and the targets, and each channel's role relative to the others:
\begin{equation}
    E_i \;=\; \mathrm{SelfAttn}\!\big([\Phi_i^{\top}, \Psi_i^{\top}]^{\top},\, [\Phi_i^{\top}, \Psi_i^{\top}]^{\top},\, [\Phi_i^{\top}, \Psi_i^{\top}]^{\top}\big)_{1:N} \;\in\; \mathbb{R}^{N \times D},
\end{equation}
where $[\Phi_i^{\top}, \Psi_i^{\top}]^{\top}$ stacks the $N{+}C$ tokens row-wise and the $(\cdot)_{1:N}$ slice keeps the $N$ channel outputs (equivalently, the channel tokens act as queries and all $N{+}C$ tokens as keys/values). The per-trial channel representations are aggregated across calibration trials and passed through a three-layer MLP $g(\cdot)$ to yield the final embeddings:
\begin{equation}
    E \;=\; g\!\left(\frac{1}{K}\sum_{i=1}^{K} E_i\right) \;\in\; \mathbb{R}^{N \times W},
\end{equation}
During training, the $K$ calibration trials are drawn at random, and their number itself varies ($K \sim \mathcal{U}\{5, \dots, 10\}$): this makes the encoder robust to how many calibration trials are available at deployment. At test time we condition deterministically on the full calibration pool ($K = 10$).

\subsubsection{Original SPINT Encoder (Baseline)}

For reference, SPINT's original encoder is the special case that \textbf{ignores the labels}. It embeds each channel's calibration activity independently through the same per-channel read-in $f_{X}(\cdot)$, averages over calibration trials, and projects to the window:
\begin{equation}
    E \;=\; g\!\left(\frac{1}{K}\sum_{i=1}^{K} f_{X}\!\big(X^{\mathrm{cal}}_i\big)\right) \;\in\; \mathbb{R}^{N \times W}.
\end{equation}
There is no attention across channels and no dependence on $Y^{\mathrm{cal}}$, so each channel is fingerprinted in isolation from its unlabeled activity alone---exactly the design that cannot detect a changed activity-to-behavior mapping on a new subject (Section~\ref{sec:intro}).

\subsubsection{Permutation Properties}

Neither encoder adds any channel-index (positional) embedding to the channel tokens, and the backbone's cross-attention treats the channels as an unordered set. As a result, the neural-ID encoder is \textbf{equivariant} and the backbone \textbf{invariant} to permutations of the channel order, and both accept an arbitrary number of channels $N$ (variable-$N$ batches are padded and masked). These properties are prerequisites for cross-subject transfer: each subject may expose an arbitrary number of channels, with no assumed correspondence to another subject's, and---as in Perich---even one subject can yield sessions with different (virtual) channel counts under different spike-sorting choices.

\subsection{Training, Inference and Evaluation}\label{sec:training}

\paragraph{Training objective}

Backbone and neural-ID encoder are trained jointly, end-to-end, from scratch, under the whole-window pipeline of Section~\ref{sec:preprocessing}. The loss is a per-bin, movement-phase-weighted mean-squared error over the $W$ scored bins of each window:
\begin{equation}
    \mathcal{L} \;=\; \frac{\displaystyle\sum_{t=1}^{W} w_{\phi(t)} \,\big\lVert \hat{\boldsymbol{y}}_t - \boldsymbol{y}_t \big\rVert_2^2 \big/ C}{\displaystyle\sum_{t=1}^{W} w_{\phi(t)}},
\end{equation}
where $\phi(t)$ is the movement phase of bin $t$ and $w_{\phi}$ the corresponding weight. Phases are weighted $w_{\text{reach}} = 5$, $w_{\text{return}} = w_{\text{random}} = 1$, $w_{\text{hold}} = w_{\text{invalid}} = 0.1$, and $w_{\text{none}} = 0$ (unlabeled bins are excluded), reproducing POYO's emphasis on the active reach. For SPINT-based models (\model{} and the original SPINT), calibration trials are drawn online for every example (variable $K$, Section~\ref{sec:architecture}), so the encoder is trained under the same few-shot regime it will face at test time. Unlike validation and test---where the calibration pool is the first $10$ trials of the block, kept disjoint from the scored portion---at training the calibration windows are sampled at random from the same training block that the decoding windows tile.

\paragraph{Optimization}

SPINT-based models are optimized with Adam \cite{DBLP:journals/corr/KingmaB14}. We use a constant learning rate for the original SPINT encoder and a cosine schedule decaying to zero for \model{}; no other scheduler is used. Hyperparameters (learning rate, weight decay, and learning-rate schedule) were selected by a random search of 30 configurations per model, trained on Perich CO only and ranked by held-in validation $R^2$; the best configuration was then kept for all datasets. The POYO baselines are trained with the original POYO code (SparseLamb optimizer, one-cycle learning-rate schedule, $\text{max\_lr} = 4\times10^{-3}$); the \emph{only} deviation from the original data path is our contiguous, SPINT-consistent split, so that POYO is trained and scored on the same intervals as every other model.

\paragraph{Adaptation modes}

We distinguish \emph{training} from \emph{fine-tuning}. \model{} is designed to be used \textbf{gradient-free}: at deployment it simply conditions on the held-out subject's labeled calibration trials, with no parameter update. Fine-tuning is used only to give the baselines a means of adaptation---they cannot otherwise operate on an unseen subject---and to measure how much gradient-based adaptation it takes to reach \model{}'s gradient-free accuracy. A fine-tuning run continues from a pretrained checkpoint and updates either the whole model (\emph{full}) or only the identity front-end (\emph{embeddings}; the \textbf{neural-ID encoder} for \model{} and SPINT, the unit embeddings for POYO); each family keeps its native optimizer and weight decay, and only the learning rate is tuned per run. The specific calibration-trial and step budgets are given with the experiment that uses them (Section~\ref{sec:setup}).

\paragraph{Inference and stitching}

A full-trial prediction is assembled from the $50\%$-overlap evaluation windows by mean-pooling the predictions of all windows that cover the same bin (POYO's stitching), yielding one velocity trajectory per trial.

\paragraph{Evaluation metric}

Decoding quality is the coefficient of determination $R^2$ between predicted and measured velocity, averaged uniformly over the two axes ($v_x, v_y$) within a session, then averaged uniformly over sessions (POYO's convention; not variance-weighted). Because all models share the same splits, windows, scored bins, stitching, and metric, their scores are directly comparable; the only differences lie in the model and in how each obtains its channel embeddings on an unseen subject (gradient-free calibration for \model{}; fine-tuning or random-initialized embeddings for the baselines).

\paragraph{Seeds and variability}

Every model is trained with three random seeds; all scores we report are the \textbf{mean $\pm$ standard deviation across seeds}.

\section{Experiments and Results}\label{sec:results}

We ask two questions. First, how well does \model{} decode out-of-distribution recordings \emph{without any parameter update} (Section~\ref{sec:exp1})? Second, if we grant the baselines the computational budget of fine-tuning and the same calibration data \model{} uses, can they acquire comparable generalization---and at what cost (Section~\ref{sec:exp2})?

\subsection{Experimental Setup}\label{sec:setup}

\paragraph{Training regimes}

To probe generalization as a function of the training distribution, we train each model under two regimes, denoted by a suffix. The \textbf{-mp} models are trained on \textbf{Perich only} (both tasks, CO and RT). The \textbf{-1} models are trained on \textbf{Perich, Churchland, and Flint}. The latter follows POYO's multi-dataset recipe with a single deliberate difference: we exclude O'Doherty from training, which lets us use it as a held-out dataset that is simultaneously new in \emph{dataset, task, and subject} for every model.

\paragraph{In- vs.\ out-of-distribution}

We call a trial \emph{in-distribution} if it belongs to a session included in the model's training data, and \emph{out-of-distribution} otherwise. There is, by construction, no overlap between the train/validation/test splits of the in-distribution data, nor between out-of-distribution data and training. Because the distinction depends on the training set, it is \textbf{model-specific}: the same recording can be in-distribution for a -1 model and out-of-distribution for a -mp one. For each out-of-distribution evaluation, the per-column signature strips of Figure~\ref{fig:exp1} (\emph{new dataset? / new task? / new subject?}) specify which axes of novelty it exercises for each training regime.

\paragraph{Baselines on out-of-distribution data}

POYO and SPINT cannot, by design, operate gradient-free on channels unseen in training. For a like-for-like zero-shot comparison we still evaluate them out-of-distribution: SPINT runs its (label-blind) neural-ID encoder on the calibration trials, and POYO initializes the embeddings of the new channels at random following its original procedure---in both cases with \textbf{no} fine-tuning. \model{} likewise receives only its calibration trials, so all models see the same calibration data. This out-of-distribution comparison is admittedly not entirely fair to the baselines: POYO is not built to operate gradient-free on an unseen subject, and although SPINT's architecture could in principle adapt from calibration, its label-blind design does not. We report their out-of-distribution scores for completeness---POYO remains an important in-distribution baseline and also takes part in the fine-tuning experiments (Section~\ref{sec:exp2}).

\paragraph{Fine-tuning experiment}

In Section~\ref{sec:exp2} we fine-tune the \textbf{-1} models for \textbf{1000 steps} (batch size 128) on a growing number of calibration trials taken from Perich CO or Perich RT. The trial budgets are \textbf{nested}---each larger set contains the smaller one, and the smallest set is exactly the pool \model{}'s neural-ID encoder uses to produce its channel embeddings---so the baselines are never given less calibration data than \model{}. We run two fine-tuning scopes: updating \emph{all} parameters (\emph{full}), or only the \emph{identity/unit embeddings} (\emph{embeddings}).

\subsection{Experiment 1: Out-of-Distribution Generalization without Adaptation}\label{sec:exp1}

\begin{figure}[t]
    \centering
    \includegraphics[width=\linewidth]{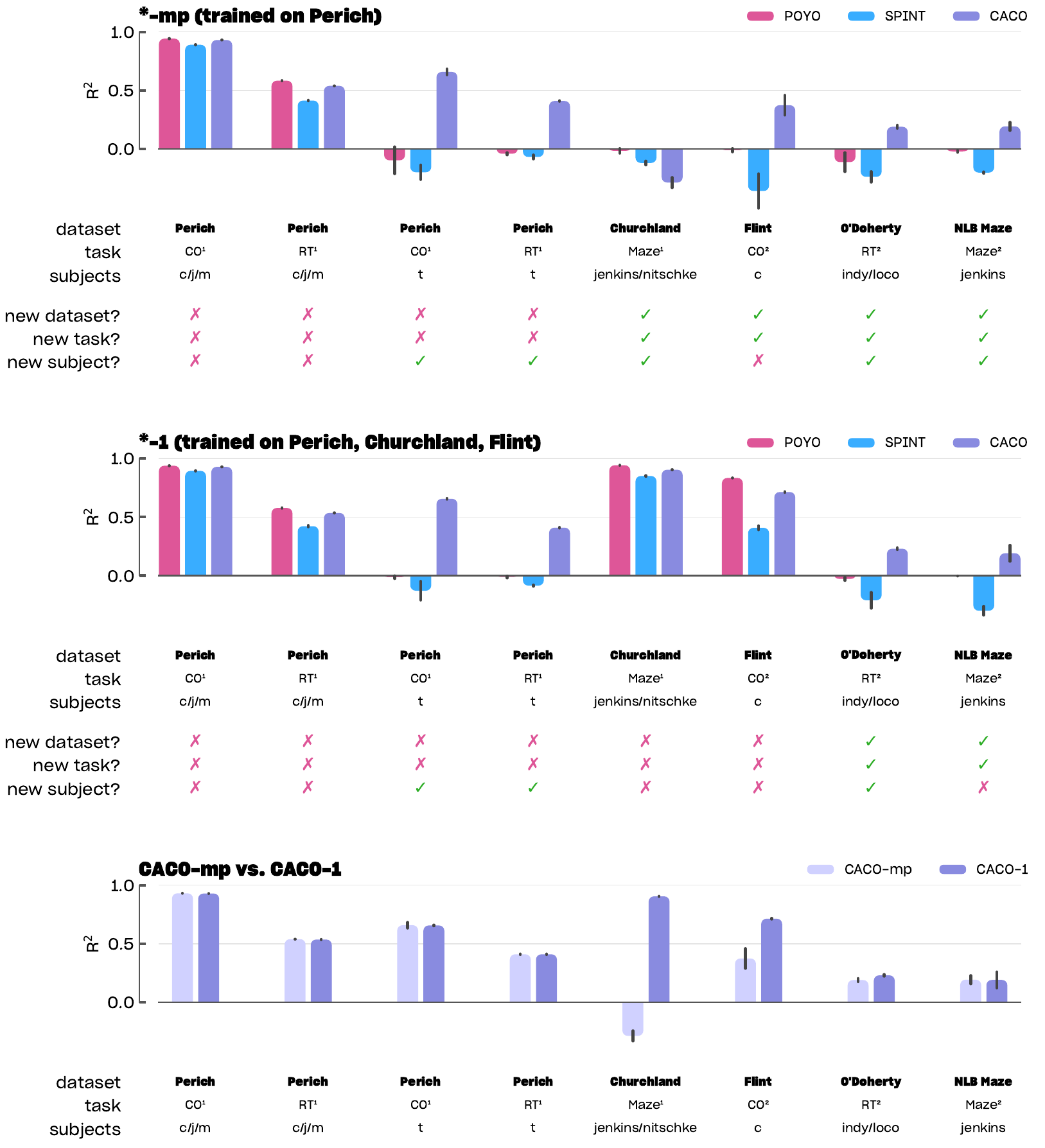}
    \caption{\textbf{In- and out-of-distribution decoding without parameter updates (Experiment 1).} Decoding $R^2$ (mean $\pm$ s.d.\ over seeds) for POYO, SPINT and \model{}, spanning both \textbf{in-distribution} test splits and \textbf{out-of-distribution} transfer. \emph{Top:} -mp models (Perich only); \emph{middle:} -1 models (Perich + Churchland + Flint); \emph{bottom:} \model{}-mp vs.\ \model{}-1. Columns run from in-distribution (left) to most shifted (right); each is one (dataset, task, subject-split) cell---Perich appears both in-distribution (subjects C/J/M) and held-out (subject T). Strips below each block give dataset / task / subjects and the \textbf{generalization signature} ($\checkmark$ = novel/OOD, $\times$ = familiar) along the \emph{new-dataset / new-task / new-subject} axes (model-specific). Error bars are $\pm 1$ s.d.\ across seeds; bars at or below $0$ match or trail the mean-velocity predictor.}
    \label{fig:exp1}
\end{figure}

Figure~\ref{fig:exp1} reports Experiment 1, covering both in-distribution and out-of-distribution evaluations.

\paragraph{In-distribution}

All models decode in-distribution test splits well, peaking on Perich CO and Churchland, where the best models exceed $R^2 = 0.9$ (Figure~\ref{fig:exp1}). In this regime POYO is marginally the strongest, \model{} follows closely, and \model{} in turn keeps a clearer margin over the original SPINT. Where the two training regimes can be compared on the same in-distribution data (Perich), the difference between -mp and -1 is minimal.

\paragraph{Out-of-distribution}

The picture changes sharply out-of-distribution (Figure~\ref{fig:exp1}). POYO and SPINT \textbf{fail in every setting}, with $R^2$ near zero (the mean-velocity predictor) or negative. \model{}, in contrast, either generalizes successfully or shows a clear trend toward generalization in all but one case---the -mp models on Churchland, where the signal distribution is presumably too far from training along all three axes at once (new dataset, task, and subject). As expected, out-of-distribution accuracy remains below the corresponding in-distribution accuracy.

Looking closer at \model{}: generalization to a \textbf{new subject of an otherwise in-distribution dataset and task} is strong---on held-out Perich subject T, $R^2 > 0.6$ for both regimes on CO, and lower but still substantial on RT, on par with the \emph{in-distribution} SPINT scores on the same task. On \textbf{Flint} (a new dataset and task, but a monkey shared with Perich), \model{}-mp---which never saw Flint---still generalizes ($R^2 \approx 0.37$), roughly matching the original SPINT model that is \emph{trained on} Flint ($\approx 0.41$), though with larger seed-to-seed variance; the in-training \model{}-1 reaches $\approx 0.71$. On \textbf{NLB Maze} (monkey shared with Churchland, a slightly different task) and \textbf{O'Doherty} (entirely new in dataset, task, and subject for both regimes), \model{} still generalizes, albeit with lower accuracy than in the cases above.

\paragraph{Which regime generalizes better}

The two regimes trade off out-of-distribution: \textbf{-mp} models are (marginally) stronger on held-out Perich (subject T), whereas \textbf{-1} models are stronger on O'Doherty and comparable on NLB Maze. We read this as a specificity--generality trade-off---having seen only Perich, -mp is tuned to its regularities, while the extra training datasets give -1 broader coverage at some cost to Perich-specific fit---though in practice the differences are small.

\subsection{Experiment 2: Can Gradient-Based Fine-Tuning Close the Gap?}\label{sec:exp2}

\begin{figure}[t]
    \centering
    \includegraphics[width=\linewidth]{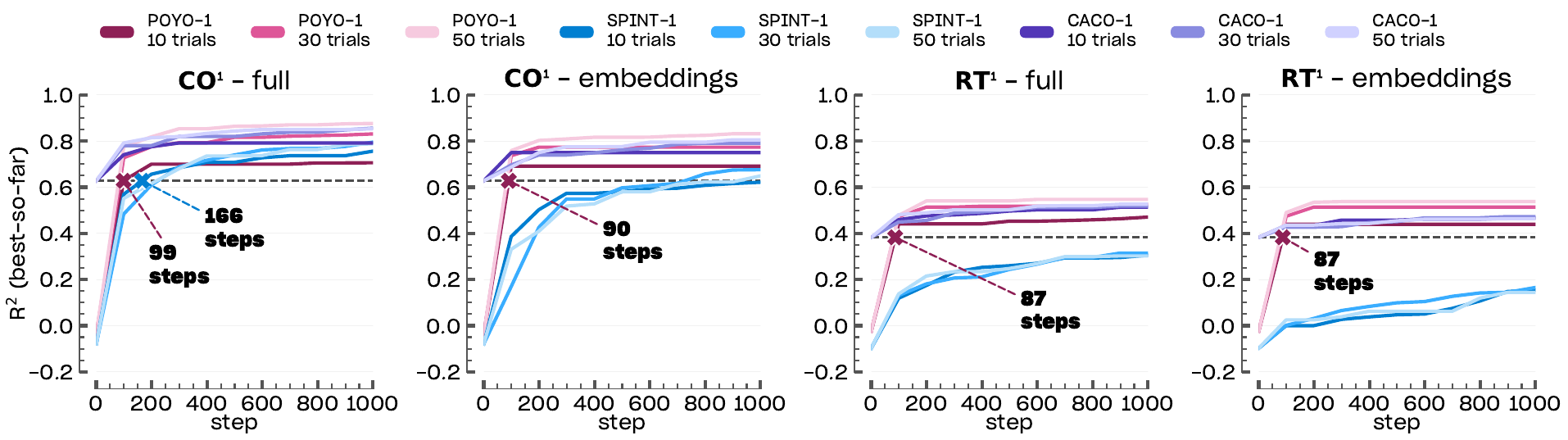}
    \caption{\textbf{Fine-tuning the -1 models toward \model{}'s gradient-free accuracy (Experiment 2).} Best-so-far validation $R^2$ vs.\ fine-tuning step for POYO, SPINT and \model{} on the held-out Perich subject, fine-tuned on Perich \textbf{CO} (left two panels) or \textbf{RT} (right two), updating the whole network (\emph{full}) or only the identity front-end (\emph{embeddings}). Shades denote the size of the \textbf{fine-tuning training set}---10/30/50 labeled trials (nested; the smallest equals the calibration pool \model{}/SPINT's neural-ID encoder consumes gradient-free)---\emph{not} the encoder's calibration pool itself. The dashed line is \textbf{\model{}'s gradient-free accuracy} (no updates). The crosses ($\times$) mark where a model's 10-trial curve first reaches that level, annotated with the step count; curves that never reach it carry no marker.}
    \label{fig:exp2}
\end{figure}

We now grant the baselines a fine-tuning budget and ask whether, and how cheaply, they can acquire the generalization \model{} obtains gradient-free, and whether \model{} retains an advantage when it too is fine-tuned. Figure~\ref{fig:exp2} reports this experiment.

\paragraph{Matching \model{} is expensive, and not always possible}

At the smallest budget (10 calibration trials, the same pool \model{} uses), fine-tuned POYO does eventually match the gradient-free \model{}, but only after \textbf{no fewer than 87 steps}---more than 10k training windows at batch size 128. Fine-tuned SPINT reaches it in only one of the four conditions. In other words, the baselines need substantial gradient-based adaptation to arrive where \model{} starts with no updates at all (Figure~\ref{fig:exp2}).

\paragraph{\model{} keeps the lead under equal budgets}

When \model{} is \emph{also} fine-tuned on the same data, no baseline surpasses it at a matched budget, confirming its advantage in this regime. Increasing the number of fine-tuning trials improves all models; at 50 trials POYO marginally overtakes \model{} at the same budget---consistent with Experiment 1, where POYO is the strongest model in-distribution, which is effectively the regime a well-fine-tuned model approaches.

\paragraph{Full vs.\ partial fine-tuning}

Across models, updating the \emph{whole} network is generally better than updating only the identity/unit embeddings. The effect is most pronounced for SPINT and weakest for POYO, whose two scopes tend to converge.

\section{Discussion}\label{sec:discussion}

\paragraph{What we contribute}

The central contribution of this work is, to our knowledge, the first motor decoder able to generalize to new subjects \textbf{few-shot and, above all, gradient-free}---with no post-deployment parameter update---within the family of motor tasks and the recording modality we consider, together with a concrete design for achieving it. The result is of scientific interest and of practical value for broadening access to BCIs: our numbers are obtained from only \textbf{10 calibration trials}, meaning that a new user could begin using a \model{}-based system after spending only tens of seconds producing a handful of calibration trials, and without waiting for any model update---something none of the competing approaches offer. This same property opens \model{} to deployment on inference-only edge devices, whose cost and power envelope differ sharply from hardware able to support backpropagation. One question we do not address is how \model{}'s accuracy degrades as time elapses between calibration and use, and whether fresh calibration sets are needed as the recording drifts.

\paragraph{Why it works}

We attribute the observed generalization to two ingredients. The first, already present in SPINT, is \textbf{channel-wise tokenization}, which---together with cross-attention---both accommodates a variable number of channels and recasts decoding as the problem of finding a smart set of channel embeddings that steer the model toward effective use of its input. The second is our \textbf{label-aware neural-ID encoder}, which exploits the behavioral covariates of the calibration examples. The spirit is that of \textbf{in-context learning}---building a model that infers from a few examples how to treat new data---though our setting is not in-context learning in the usual sense: the calibration examples are not presented at the same level as the trial to be decoded, but act instead as learned, per-channel ``positional'' embeddings.

\paragraph{On scale}

In our results, data scale is secondary: training on more datasets is not always beneficial, and when it is, the margin is small. We remain open to the possibility that at larger scales the picture could change. A recent industry report \cite{neuralink2026pretraining} suggests that large-scale self-supervised pretraining---on the order of 50,000 hours---can enable cross-session generalization with minimal performance loss; notably, however, those tests were still within the same subject the model was trained on.

\paragraph{Negative $R^2$ out-of-distribution}

Some baselines produce negative $R^2$ on out-of-distribution data. An $R^2$ of $0$ corresponds to predicting the per-covariate mean; $R^2 < 0$ means the predictions are \emph{worse} than that constant. This is possible precisely because these are out-of-distribution tests: SPINT's encoder, trained without the ability to relate activity to labels, and POYO's randomly initialized unit embeddings, can feed the decoder actively misleading channel identities, driving systematically wrong---at times anti-correlated---velocity predictions rather than merely uninformative ones.

\paragraph{On the tasks}

Every task we study measures two time-varying covariates---velocities in an orthogonal reference frame, with device-dependent meaning. This is what lets us reuse the same two learnable behavioral queries and extend to new tasks without friction. It leaves open what mechanisms would be needed to generalize to tasks with a \emph{different number} of covariates, or the same number but different physics. More fundamentally, the motor behaviors considered here are \textbf{low-dimensional}: reach kinematics are well captured by a small number of latent factors, and the underlying motor-cortical population activity is known to occupy a low-dimensional neural manifold. Whether the approach transfers to higher-dimensional, more complex problems---such as attempted or imagined speech decoding---remains an open and important question.

\paragraph{The remaining gap}

Finally, \model{} still leaves a gap to in-distribution performance. The accuracy it reaches is high (e.g., on Perich), but whether it is high \emph{enough} must be judged application by application. Because \model{} is optimized to minimize in-distribution error, it is expected that in-distribution accuracy generally upper-bounds the out-of-distribution one. Loss functions less anchored to the in-distribution data---or at least to its labels---for instance self-supervised objectives used alongside our setup, are a promising direction for narrowing this gap further.

\section{Conclusions}\label{sec:conclusions}

We presented \model{}, a cross-attention motor decoder that generalizes to unseen subjects---and, with encouraging early evidence, to unseen tasks and datasets---\textbf{gradient-free and from only a handful of labeled calibration trials}, by replacing SPINT's label-blind neural-ID encoder with one that reads the calibration labels to infer each channel's functional role. Across five primate datasets it substantially outperforms POYO and SPINT out-of-distribution, where both fail, and it retains the advantage even when the baselines are allowed to fine-tune on the same data. By removing post-deployment training from the loop, \model{} points toward BCIs that a new user can operate after seconds of calibration, on inference-only hardware.

%

\bibliographystyle{ieeetr}
\bibliography{refs}

\end{document}